\documentclass[conference,a4paper]{IEEEtran}
\IEEEoverridecommandlockouts
\usepackage{cite,url}
\usepackage{amsmath,amssymb,amsfonts}
\usepackage{algorithm}
\usepackage{algpseudocode}
\usepackage{graphicx}
\usepackage{textcomp}
\usepackage{comment} 
\usepackage{booktabs}
\usepackage{xcolor}
\usepackage{flushend}
\usepackage{float}
\usepackage{placeins}
\usepackage{multicol}
\def\BibTeX{{\rm B\kern-.05em{\sc i\kern-.025em b}\kern-.08em
    T\kern-.1667em\lower.7ex\hbox{E}\kern-.125emX}}
\begin{document}

\title{FARoS: Feedforward-Aware Routing-integrated Scheduler in Quantum Circuit Compilation%
\thanks{A shorter version of this work has been accepted for publication at the 2027 Design, Automation and Test in Europe Conference (DATE 2027).}
\thanks{The work of R. Das and B. B. Bhattacharya was supported by the ANRF Prime Minister Professorship Grant at IIEST, Shibpur, India.}}

\author{
\IEEEauthorblockN{Rakesh Das, Hafizur Rahaman, Susmita Sur-Kolay, and Bhargab B. Bhattacharya}
\IEEEauthorblockA{
School of VLSI Technology\\
Indian Institute of Engineering Science and Technology, Shibpur\\
Howrah, India\\
Email: rakesh.vlsi@scholars.iiests.ac.in, hafizur@vlsi.iiests.ac.in,\\
surkolay@gmail.com, bhargab.bhatta@gmail.com
}
}

\maketitle
\pagestyle{plain}
\thispagestyle{plain}

\begin{abstract}
Quantum circuit compilation typically performs mapping of logical (algorithmic) to physical qubits keeping device topology in mind, and then optimizes scheduling. However, routing affects this mapping and alters physical cost of subsequent interactions. We introduce FARoS, a feedforward-aware scheduler that interleaves backend-aware logical scheduling with bounded physical routing and propagates the resulting mapping into subsequent scheduling decisions. Across 172 matched compilation cases on 27- and 64-qubit backends, FARoS improves in 106 cases, and we observe the aggregate reductions in routed two-qubit count of 11.65\% and 4.05\%, respectively, over the matched staged baseline. FARoS-Safe retains all 106 improvements while preventing the 24 observed losses under the selected lexicographic routing metric. We further examine the effects of block capacity, scheduling weights, and circuit size on routing quality and compilation runtime. Conventional SABRE achieves lower aggregate routed two-qubit counts and shorter compilation times on both benchmark suites. In a separate post-routing study, a crosstalk-aware policy reduces modeled crosstalk by 80.00\% with a 13.99\% mean depth increase, whereas a cost-sensitive policy achieves a 9.05\% reduction with only a 1.26\% depth increase. On three preselected IBM hardware cases, routed CZ counts are reduced by 9.1–26.4\%, with improved Hellinger-fidelity point estimates in all three executions; improvements for H1 and H2 are supported by 95\% finite-shot bootstrap confidence intervals. These results demonstrate the benefit of feeding routing-integrated physical information forward into scheduling. The implementation and experimental artifacts are publicly available at \url{https://github.com/rakesh0689-lgtm/FARoS}.
\end{abstract}


\section{Introduction}
\label{sec:introduction}

Executing a quantum circuit on connectivity-constrained hardware requires mapping logical qubits to physical qubits and routing non-local interactions through the device coupling graph. The additional two-qubit operations introduced during this process are particularly expensive on present-day quantum processors, and may substantially increase circuit depth and execution error\cite{li2019tackling, zulehner2018efficient,murali2019noise}. Consequently, compilation quality depends not only on the operations which are executed, but also on the physical qubit configuration under which subsequent interactions are considered.

Routing also changes the physical state on which later scheduling decisions depend. A routing step may permute the
logical-to-physical mapping, thus changing the distance and backend cost of interactions that become ready afterward. If the
scheduler continues to evaluate those operations using the earlier mapping, its decisions no longer reflect the physical
state produced by compilation. Existing quantum compilation research has extensively considered hardware-aware mapping, routing, and optimization~\cite{park2022fast,guerreschi2018two,gao2026subgraph,quetschlich2023compiler}, while backend information has also been propagated into earlier synthesis decisions~\cite{yu2025backend,schmid2026alternating}. Our focus is complementary. We ask whether the physical mapping produced by a routing decision can itself be fed forward to influence the dependency-ready logical operations that should be scheduled next.

To this end, we introduce a \emph{physically feedforward-aware pre-routing scheduler}. Instead of fixing the logical order
before routing, the scheduler repeatedly evaluates the dependency-ready frontier, selects a small block of operations, routes
that block, and uses the resulting logical-to-physical mapping in the next scheduling step. Routing therefore becomes part of the compiler state used to guide subsequent scheduling decisions. The method builds on an existing routing engine and does not rely on machine learning or workload-specific tuning.

Further, crosstalk arises when quantum operations being executed concurrently on nearby hardware resources interfere with one another. The effective error rate of a quantum gate can depend on the activity of neighboring regions of the device. This effect is particularly relevant for
parallel two-qubit operations on nearby couplers, motivating that scheduling policies should avoid simultaneous operations in neighboring regions of the device.

For the post-routing study, physical proximity in the coupling graph is used as a crosstalk proxy, so that concurrently executable
two-qubit gates acting on nearby hardware regions receive a larger penalty.

The main contributions of this work are as follows:
\begin{itemize}
    \item \textbf{Feedforward-aware routing-integrated scheduling:} We introduce FARoS, which interleaves backend-aware logical scheduling with bounded physical routing and propagates the resulting logical-to-physical mapping to subsequent scheduling decisions.

    \item \textbf{Deterministic loss protection:} We develop FARoS-Safe, a deterministic portfolio mechanism that retains the observed FARoS improvements while replacing losses with the matched baseline under the selected lexicographic routing-quality criterion.

    \item \textbf{Crosstalk-aware post-routing scheduling:} We formulate a physical-proximity-based crosstalk proxy and develop scheduling policies that trade modeled crosstalk against circuit depth and accumulated gate error.

    \item \textbf{Comprehensive compilation and hardware evaluation:} Across 172 matched compilation cases, FARoS improves routing quality and circuit depth on the effective cases, while the post-routing policies substantially reduce the modeled crosstalk cost. On three preselected IBM hardware cases, the resulting circuits reduce routed CZ overhead and exhibit improved Hellinger-fidelity point estimates \cite{javadi2024quantum}.
\end{itemize}

The remainder of this paper is organized as follows. Section~II provides the necessary background, and Section~III presents the motivation and problem formulation. Section~IV reviews related work. Section~V describes the proposed scheduling framework, including routing-integrated feedforward scheduling and post-routing crosstalk-aware scheduling. Section~VI describes the experimental setup, Section~VII presents the evaluation results, and Section~VIII concludes the paper. Additional experimental results are provided in the appendices.

\section{Background }
\label{sec:background}

\subsection{Quantum Circuit Dependencies}

A quantum circuit $C$ consists of a sequence of gate operations which acts on a set of algorithmic qubits $Q=\{q_0,q_1,\ldots,q_{n-1}\}$. Henceforth, we use the term algorithmic qubits to refer to the
qubits of the input circuit, unlike the physical qubits of the target hardware.
The order of independent gate operations in $C$ can be changed without altering the computation. This allows the compiler to consider different gate orders during scheduling and routing
\cite{itoko2020scheduling,li2019tackling,deng2020codar}.

The dependencies among gate operations are represented by a directed acyclic graph (DAG),
$G=(V,E)$, where each vertex represents a gate and a directed edge $(g_i,g_j)\in E$ indicates gate dependency. Such an edge implies 
that $g_i$ must precede $g_j$. Let $Q(g)$ denote the qubits on which gate $g$ acts and
$\operatorname{pred}(g)$ its immediate predecessors in $G$. For a set $U\subseteq V$ of
operations which have already been scheduled, the set of ready gates can be defined as
\[
\mathcal{F}(U)=\{g\in V\setminus U\mid \operatorname{pred}(g)\subseteq U\}.
\label{eq:ready_set}
\]
The corresponding set of ready two-qubit (2Q) gates is
\[
\mathcal{F}_2(U)=\{g\in\mathcal{F}(U)\mid |Q(g)|=2\}.
\label{eq:ready_2q}
\]

When several gates are ready, their order of selection is not uniquely determined by the DAG.
In this scenario, it provides scheduling freedom without changing the dependencies of the original circuit.
A ready 2Q gate, however, may not be directly executable on the target hardware because its
qubits may be mapped to nonadjacent physical qubits.

\subsection{Qubit Mapping and Routing}

For $C$ to be executed on a quantum hardware, it must satisfy the physical connectivity constraints
and the supported gate set of the target architecture. Thus, quantum compilers address these constraints
through gate decomposition, qubit mapping, routing and hardware-specific scheduling
\cite{zulehner2018efficient,li2019tackling,murali2019noise,itoko2020scheduling}.

Hardware connectivity is represented by a coupling graph $G_c=(P,E_c)$, where
$P=\{p_0,p_1,\ldots,p_{m-1}\}$ is the set of physical qubits and $E_c$ denotes the supported 2Q interactions \cite{park2022fast,gao2026subgraph}.
Let $n=|Q|$ and $m=|P|$ denote the number of algorithmic and physical qubits respectively, then for $n\leq m$, each algorithmic qubit is assigned to a specific physical qubit using different mapping scheme $\pi:Q\rightarrow P.$

Consider a 2Q gate acts on algorithmic qubits $q_i$ and $q_j$ is mapped to physical qubits
$\pi(q_i)$ and $\pi(q_j)$, respectively. Now, if the mapped qubits are not adjacent then the routing
operations are needed before the gate can be executed \cite{Cowtan:2019oxd,li2019tackling}.
The resulting circuit must also conform to the gate set and corresponding interaction supported
by the target hardware.

The SWAP gates introduced during routing change the assignment of algorithmic qubits to physical
qubits. Subsequent gates must therefore be evaluated under the updated mapping. SABRE and LightSABRE account for these changes when selecting routing operations
\cite{li2019tackling,zou2024lightsabre}.

Physical connectivity is not the only metric considered in quantum compilation. Gate error rates
and gate execution durations may also vary across physical qubits and their connections
\cite{tannu2019not,murali2019noise,yu2025backend}. Moreover, simultaneous gate execution
may introduce crosstalk, which motivates hardware-aware scheduling policies
\cite{murali2020crosstalk,zhong2025cycle}.

\section{Motivation and Problem Formulation}

\subsection{Motivating Example}

\begin{figure}[h!]
    \centering
    \includegraphics[width=\columnwidth]{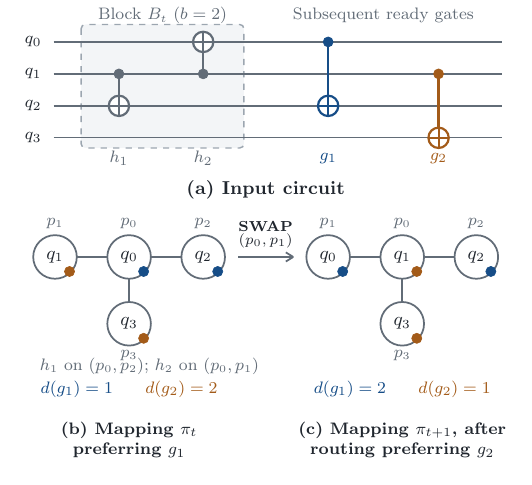}
    \caption{Effect of routing on subsequent gate selection. (a) Input circuit and block $B_t$.
    (b) Mapping before routing. (c) Mapping after routing. The change in physical distances
    reverses the distance-based preference between $g_1$ and $g_2$.}
    \label{fig:motivating_feedback}
\end{figure}

Fig.~\ref{fig:motivating_feedback} illustrates how routing a block can influence the
selection of subsequent gates. Consider the four-qubit circuit in
Fig.~\ref{fig:motivating_feedback}(a). The current block $B_t$ contains two CNOT gates,
$h_1$ and $h_2$, after which both $g_1$ and $g_2$ become ready.

Initially, each algorithmic qubit $q_i$ is mapped to physical qubit $p_i$ under a fixed mapping scheme (in Fig.~\ref{fig:motivating_feedback}(b)), gate $h_1$ acts on nonadjacent physical qubits
$p_0$ and $p_2$. In order to make interaction, we insert a SWAP gate between $p_0$ and $p_1$.
Both $h_1$ and $h_2$ can then be executed under the resulting mapping.

Before routing $B_t$, gate $g_1$ connects adjacent physical qubits, whereas the distance
between the mapped qubits of $g_2$ is two. After routing, these distances become two and one,
respectively, as shown in Fig.~\ref{fig:motivating_feedback}(c). Thus, the gate favored by
the distance criterion changes from $g_1$ to $g_2$.

The example illustrates why a scheduling decision based on the initial mapping may no longer
be favorable after routing. FARoS accounts for this dependence by evaluating the next set of
ready gates under the mapping returned by the router.
\subsection{Problem Formulation of FARoS}

Given a quantum circuit $C$, its dependency graph $G$, a hardware description $H$ and an
initial mapping $\pi_0$, our goal is is to select a gate order that
preserves the circuit dependencies while reducing the overhead introduced during routing.
The hardware description $H$ includes the coupling graph and the available calibration data.

Rather than determining the entire gate order before routing, FARoS schedules and routes the
circuit in successive blocks. Let $B_t$ denote the ordered sequence of gates selected for
block $t$ under the current mapping $\pi_t$. Routing the block produces
\[
(R_t,\pi_{t+1})=\operatorname{Route}(B_t,\pi_t,H),
\label{eq:block_routing}
\]
where $R_t$ is the routed block and $\pi_{t+1}$ is the resulting mapping.

The dependency state changes as gates are selected, while $\pi_t$ remains fixed throughout
the construction of $B_t$. Once the block has been routed, the resulting mapping
$\pi_{t+1}$ is used to schedule the remaining gates. The scheduler can thus account for
changes in physical distances, gate error rates and durations without modifying the
underlying routing algorithm.

The objective is to reduce routed gate counts and depth-related costs by exploiting scheduling freedom of the input circuit using this blockwise compilation scheme. The corresponding scheduling strategy and routing-quality criteria are presented in Section~\ref{sec:method}.

After routing, scheduling decisions also affect which gates are executed concurrently. Two-qubit gates acting on nearby physical qubits may interfere even when they do not share qubits. Given a routed circuit and the hardware description $H$, we also study the problem of scheduling gates to reduce crosstalk while limiting the increase in circuit depth. Gate dependencies and physical resource constraints must be satisfied without altering the routed circuit. The corresponding crosstalk model and scheduling policies are presented in Section~\ref{subsec:crosstalk_method}.

\section{Related Work}
\label{sec:related}

Qubit mapping on connectivity-constrained quantum processors has been studied with both exact and heuristic methods. SAT/SMT
formulations can provide optimal solutions for small instances~\cite{seino2023smt}, whereas practical compilers instead rely on heuristic placement and routing, including SABRE~\cite{li2019tackling} and its recent advancement LightSABRE extension~\cite{zou2024lightsabre}, to scale to larger circuits. Recent works have improved the scalability of optimal layout synthesis~\cite{lin2023scalable,lin2025ml,ping2025assessing}. Park \emph{et al.} combine recursive graph-isomorphism-based initial mapping with an adaptive lookahead block to reduce SWAP gates and runtime. More recently, Gao \emph{et al.} reduce the initial-mapping search space through density-aware subgraphs and employ a heuristic mapping cost that accounts for both preceding and immediately executable interactions. These approaches optimize the mapping or routing process itself. In contrast, the routed physical mapping is retained as compiler state and propagated to subsequent scheduling decisions.

Scheduling has also been studied along with mapping and routing\cite{Cowtan:2019oxd}. Prior approaches consider temporal planning, two-step scheduling and routing, and exact or heuristic quantum-operation scheduling~\cite{venturelli2017temporal,guerreschi2018two}. Cheng et al.~\cite{cheng2024robust} combine ready-gate scheduling with routing and limited-depth search over future gate choices. Other approaches incorporate timing and resource constraints into mapping~\cite{lao2021timing}, while QM-DLA employs dynamic lookahead
to reduce routing overhead~\cite{liu2024qm}. Hardware effects have further motivated scheduling and compilation methods that account for crosstalk, gate duration, and backend characteristics ~\cite{xie2022suppressing,quetschlich2023compiler}. 

Hardware-aware scheduling has also been used to mitigate crosstalk and account for device timing. Murali et al.~\cite{murali2020crosstalk} mitigate crosstalk through gate scheduling. TRIM~\cite{khadirsharbiyani2023trim} uses iterative crosstalk-aware qubit mapping, whereas CYCO~\cite{zhong2025cycle} targets ZZ crosstalk through cycle-aware scheduling, and CAMEL~\cite{lu2024camel} combines crosstalk-aware mapping and scheduling for frequency-tunable devices. These methods assume hardware and interference models which differ from the
backend model used in our experiments. We therefore use the earlier methods to position the scheduling problem rather than as direct
numerical baselines. 

Most closely related work by Schmid \emph{et al.} alternate ZX-circuit extraction with hardware routing, allowing routing evaluations to
guide subsequent extraction choices~\cite{schmid2026alternating}. Our work targets a different compiler boundary: we repeatedly
schedule dependency-ready two-qubit operations, physically route a bounded selected block, and propagate, that is feedforward, the resulting
logical-to-physical permutation into the  scheduling decision for the next block of the logical circuit.

\section{Proposed Scheduling Framework}
\label{sec:method}

The proposed framework considers scheduling at two stages of quantum circuit compilation. Before routing, FARoS reorders dependency-ready operations. For this purpose, it uses the mapping returned by the router to guide subsequent gate selection. We also investigate crosstalk-aware scheduling after routing, where the physical circuit is fixed and scheduling decisions account for concurrently executable two-qubit gates. The two stages are evaluated separately.

The scheduler keep track of both the logical dependency state and the current logical-to-physical mapping. Instead of determining
the complete operation order before routing, it selects a small block from the ready frontier and routes that block under
the current mapping. The mapping produced by the router is then used when the next set of ready operations is considered.

\subsection{Dependency-Aware Block Construction}
\label{subsec:block_construction}

The scheduling freedom available to FARoS depends on the number of ready 2Q gates at each
step. Although some circuits provide several such gates simultaneously, where in some cases, additional
2Q gates become ready only after preceding single-qubit operations have been scheduled.

FARoS first traverses the dependency DAG by repeatedly selecting the first ready gate in the
original circuit order. During this traversal, it checks whether $|\mathcal{F}_2(U)|\geq 2$
at any step. The traversal is performed on a separate dependency state and does not modify
the circuit or its physical mapping and its outcome determines how the routing blocks are
constructed.

When competing 2Q gates are identified during the initial traversal, then at most $b$ gates in each block are selected from the ready set. If multiple 2Q gates
are ready, then their physical costs under the current mapping are considered to determine
next gate.

Otherwise, ready non-2Q gates are scheduled in circuit order until at least
two 2Q gates become ready or no further non-2Q operation can be selected. This procedure
provides additional scheduling alternatives maintaining the dependencies of any
remaining 2Q operation. The selected non-2Q gates are included in the current block,
after which the available 2Q gates are considered for selection. In this case, $b$
limits the number of 2Q gates rather than the total number of gates in a block.

In both procedures, the ready set is updated after each gate selection. The physical
mapping $\pi_t$, however, remains fixed throughout the construction of $B_t$.

\subsection{Backend-Aware Candidate Selection}
\label{subsec:candidate_selection}

The selection of a ready 2Q gate is measured using four metrics; the distance between
its mapped qubits, the physical distances of subsequent interactions, the gate-error
estimate and the gate duration. These metrics are evaluated under the mapping
$\pi_t$ used to construct the current block.

\subsubsection{Physical Distance}

Physical distance is commonly used to guide routing decisions in quantum compilation
\cite{li2019tackling,park2022fast,zou2024lightsabre}. For a gate $g$ acting on algorithmic
qubits $q_i$ and $q_j$, let $p_i=\pi_t(q_i)$ and $p_j=\pi_t(q_j)$ denote their physical
mapping. The distance $d(g)$ is the shortest-path length between $p_i$ and $p_j$
in the coupling graph, treating each connection as bidirectional for distance computation.
For an architecture with $m$ physical qubits, $d(g)$ is set to $m+1$ if no path exists
between the mapped qubits.

\subsubsection{Lookahead Cost}

FARoS also considers future 2Q operations in the
dependency DAG. For this purpose, a breadth-first traversal of the successors of $g$ in the DAG identifies up to $K$
subsequent 2Q operations with known physical mapping.
Let $g^{(1)},\ldots,g^{(k)}$ denote the resulting sequence, where $k\leq K$ and their physical
distances under $\pi_t$ define the lookahead cost
\[
f(g)=\sum_{i=1}^{k}\gamma^{i-1}d\bigl(g^{(i)}\bigr),
\label{eq:lookahead_cost}
\]
where $\gamma\in[0,1]$ determines the relative contributions of future interactions.
Smaller values of $\gamma$ indicate the earlier interactions whereas their distances are computed using the current mapping $\pi_t$.

\subsubsection{Gate Error and Duration}

Hardware-aware compilation considers the variation in gate error rates and execution times
across physical qubits and their connections \cite{murali2019noise,tannu2019not,yu2025backend}.
Let $\epsilon_g(p_i,p_j)$ denote the calibrated error rate of gate $g$ acting on physical
qubits $p_i$ and $p_j$, and $\epsilon_q(p)$ an error probability associated with physical
qubit $p$. Assuming independent errors, the error estimate for $g$ is given by
\[
e(g)=1-\bigl(1-\epsilon_g(p_i,p_j)\bigr)
\prod_{p\in\{p_i,p_j\}}\bigl(1-\epsilon_q(p)\bigr).
\label{eq:gate_error_cost}
\]

In the experimental configuration, gate selection relies on calibrated gate error rates
without introducing separate per-qubit error probabilities, therefore setting the value of $\epsilon_q(p)$ to 0 reduces the estimate to $e(g)=\epsilon_g(p_i,p_j)$.

The gate duration $\tau(g)$ is obtained from the calibration data for the mapped qubits
and expressed in nanoseconds. When the error rate or duration for $(p_i,p_j)$ is unavailable,
the corresponding value for $(p_j,p_i)$ is used and if neither is available then the mean value
for the same gate type is considered. A default value zero is used in case of absence of calibration data. These estimates are used for gate selection before routing.

\subsubsection{Scheduling Score}

Since distance, lookahead, error and duration have different scales, each quantity is
normalized over the current set of ready 2Q gates. For $x\in\{d,f,e,\tau\}$, let
$x_{\min}$ and $x_{\max}$ denote the minimum and maximum candidate values, respectively.
The normalized value is given by
\[
\hat{x}(g)=
\begin{cases}
\dfrac{x(g)-x_{\min}}{x_{\max}-x_{\min}}, & x_{\max}>x_{\min},\\[5pt]
0, & x_{\max}=x_{\min}.
\end{cases}
\label{eq:normalization}
\]

The backend-aware scheduling score combines the normalized quantities through
\[
\begin{aligned}
S(g;\pi_t)={}&w_d\hat d(g)+w_f\hat f(g)&+w_e\hat e(g)+w_\tau\hat\tau(g).
\end{aligned}
\label{eq:scheduling_score}
\]
The weights $w_d$, $w_f$, $w_e$ and $w_\tau$ determine the relative
contributions of the four scheduling quantities.

The gate with the lowest score is preferred. Ties are resolved by comparing the normalized values of $d$, $f$, $e$ and $\tau$ in lexicographic order, followed by the original circuit order. Backend-aware selection is performed only when the scheduling quantities can be evaluated for all ready 2Q gates and at least two of
these gates differ in one or more of the four quantities. Otherwise, the baseline choice is retained.

The scheduling score identifies the preferred gate among the ready operations. The final
selection also depends on the resulting routing cost, as described in the following subsection.

\subsection{Routing-Based Candidate Evaluation}
\label{subsec:candidate_evaluation}

The order in which gates are passed to the router can influences the number of routing
operations. So, the routing cost of alternative gate
selections is evaluated before determining the next operation in a block.

For comparison, a staged baseline follows the same block construction and mapping
updates as FARoS but selects ready gates in circuit order, without backend-aware
selection or candidate routing. Let $g_B$ denote the gate selected according to the
baseline rule and $g_F$ the gate preferred by the scheduling score. The baseline selects the first ready gate in circuit order. When preceding non-2Q gates
are scheduled to make further 2Q gates available, $g_B$ is the first ready 2Q gate.

If the two gate choices differ, their routing costs are evaluated separately. For circuits
in which the initial DAG traversal identifies competing ready 2Q gates, the candidate circuits
consist of individual gates, $C_B=(g_B)$ and $C_F=(g_F)$.

If the initial traversal finds no competing ready 2Q gates, the comparison includes the
gates already selected for the current block. Denoting these gates by $A_t=(a_1,\ldots,a_r)$,
the two candidate circuits are
\[
C_B=(a_1,\ldots,a_r,g_B), \qquad
C_F=(a_1,\ldots,a_r,g_F).
\]
Both circuits are routed independently from $\pi_t$ using identical routing settings. Now, let $R_B$ and $R_F$ denote the resulting routed circuits using baseline and FARoS method respectively.

The quality of a schedule for a circuit  (i.e.,routing cost) is evaluated using the metric 
\[ M=(N_{2Q},D,N_g), \]

where $N_{2Q}$, $D$ and $N_g$ denote the 2Q gate count, depth and total gate count of
the routed circuit, respectively, and they are compared in lexicographic order,
with priority given to $N_{2Q}$, followed by $D$ and $N_g$.

The gate $g_F$ is selected if its routing cost is lower than or equal to that of $g_B$
under $M$; otherwise, $g_B$ is retained. Thus, FARoS
retains its preferred gate when the routing costs are equal.

A lower routing cost for a candidate circuit does not necessarily imply a lower cost
for the completed block or the entire circuit. For circuits with competing ready 2Q gates identified during the initial traversal,
candidate routing is omitted at $b=1$, while score-based gate selection is retained.

\subsection{Physical Mapping Propagation}
\label{subsec:routing_feedback}

After the gate selection, the block $B_t$ is routed under $\pi_t$ using the SABRE implementation
in Qiskit \cite{li2019tackling,zou2024lightsabre} as described in (\ref{eq:block_routing}).

The insertion of SWAP gates during routing procedure may alter the physical mapping. As illustrated in
Fig.~\ref{fig:motivating_feedback}, this change can influence the selection of subsequent
gates. The scheduling score $S(g;\pi_{t+1})$ is therefore evaluated using the updated
mapping information for the next block.

Candidate routing is used only to compare gate selections. The mapping $\pi_t$ remains
fixed during block construction and is replaced by $\pi_{t+1}$ only after routing the
completed block.

In the Qiskit implementation \cite{javadi2024quantum}, each block retains all algorithmic
qubits, including those not involved in its gates. Routing starts from the current
mapping $\pi_t$, and the physical mapping returned by the transpiler is used to
construct the next block.

\subsection{Overall Scheduling Procedure}
\label{subsec:algorithm}

Algorithm~\ref{alg:FARoS} presents the overall scheduling and routing procedure. Let $U$ denote the set of gates already selected, $B$ is the current block, $\mathcal{R}$ is the sequence of routed blocks, and $\pi$ indicates the current qubit mapping. Here, the block-construction mode is determined by \textsc{SelectMode}, which performs the initial DAG traversal. Next, for direct block construction, a block contains at most $b$ gates. In the expanded procedure, only 2Q gates count is considered for block limit. So, $c(B)$ denotes the total gate count of $B$ in the direct procedure and its 2Q gate count otherwise.

\begin{algorithm}[t]
\caption{FARoS: Routing-integrated scheduling}
\label{alg:FARoS}
\begin{algorithmic}[1]
\Require Dependency DAG $G=(V,E)$, hardware $H$, initial mapping $\pi_0$, block capacity $b$, scheduling parameters
\Ensure Sequence of routed blocks $\mathcal{R}$

\State $U\gets\emptyset$, $\pi\gets\pi_0$, $\mathcal{R}\gets()$
\State $\mathit{mode}\gets\Call{SelectMode}{G}$
\While{$U\neq V$}
    \State $B\gets()$
    \While{$c(B)<b$ \textbf{and} $U\neq V$}
        \State $(B,U)\gets\Call{ScheduleNon2Q}{G,B,U,\mathit{mode}}$
        \State $\mathcal{F}\gets\Call{Ready}{G,U}$
        \State $\mathcal{F}_2\gets\{g\in\mathcal{F}:|Q(g)|=2\}$
        \State \textbf{if} $\mathcal{F}=\emptyset$ \textbf{then break}
        \State $g_B\gets\Call{Default}{\mathcal{F},\mathit{mode}}$
        \State $g^\star\gets g_B$
        \If{$|\mathcal{F}_2|\geq 2$ and candidates are eligible}
            \State $g_F\gets\arg\min_{g\in\mathcal{F}_2} S(g;\pi)$
            \State $g^\star\gets\Call{Select}{g_B,g_F}$
        \EndIf
        \State $B\gets B\Vert g^\star$
        \State $U\gets U\cup\{g^\star\}$
    \EndWhile
    \State $(R,\pi')\gets\Call{Route}{B,\pi,H}$
    \State $\mathcal{R}\gets\mathcal{R}\Vert(R)$
    \State $\pi\gets\pi'$
\EndWhile
\State \Return $\mathcal{R}$
\end{algorithmic}
\end{algorithm}

In the expanded procedure, \textsc{ScheduleNon2Q} selects ready non-2Q gates in circuit order and updates $U$ until at least two 2Q gates become ready or no further ready non-2Q gate remains whereas in the direct procedure, $B$ and $U$ remain unchanged. The \textsc{Ready} procedure returns the set of dependency-ready gates. Here, \textsc{Default} selects the first ready gate in the direct procedure and the first ready 2Q gate in the expanded procedure.

Backend-aware selection procedure is performed when the scheduling parameters are available for all ready 2Q gates and differ for at least two of them. The preferred gate $g_F$ is obtained by checking the scheduling score, and the ties are resolved as described in Section~\ref{subsec:candidate_selection}. The \textsc{Select} procedure returns either $g_B$ or $g_F$ according to the acceptance rules presented in Section~\ref{subsec:candidate_evaluation}.

Now, once a block is constructed, \textsc{Route} procedure invokes the routing engine under the current mapping $\pi$. The resulting block $R$ is appended to $\mathcal{R}$, and the updated mapping $\pi'$ is used for scheduling the next block.

\subsection{FARoS-Safe}
\label{subsec:faros_safe}

Although the routing-based candidate evaluation favors locally preferable gate choices, it does not guarantee an improvement in the overall compilation. We therefore introduce FARoS-Safe, which independently compiles the input circuit using FARoS and the matched staged baseline under identical compilation settings.

For a sequence of routed blocks $\mathcal{R}=(R_1,\ldots,R_T)$, the cumulative routing cost is defined as
\[
\label{eq:cumulative_routing_cost}
\begin{aligned}
M(\mathcal{R})=\Bigg(&\sum_{t=1}^{T}N_{2Q}(R_t),
                    &\sum_{t=1}^{T}D(R_t),
                     \sum_{t=1}^{T}N_g(R_t)\Bigg),
\end{aligned}
\]
where $T$ denotes the number of routed blocks. The depth component is the sum of individual routed-block depths rather than the depth of the reconstructed circuit.


\begin{algorithm}[t]
\caption{FARoS-Safe portfolio selection}
\label{alg:FARoS_safe}
\begin{algorithmic}[1]
\Require Circuit $C$, fixed compilation configuration
\Ensure Selected sequence of routed blocks
\State $\mathcal{R}_B\gets\Call{BaselineCompile}{C}$
\State $\mathcal{R}_F\gets\Call{FARoSCompile}{C}$
\State $M_B\gets M(\mathcal{R}_B)$
\State $M_F\gets M(\mathcal{R}_F)$
\If{$M_F<_{\mathrm{lex}}M_B$}
    \State \Return $\mathcal{R}_F$
\Else
    \State \Return $\mathcal{R}_B$
\EndIf
\end{algorithmic}
\end{algorithm}

As shown in Algorithm~\ref{alg:FARoS_safe}, the FARoS result is selected only when its cumulative routing cost is lexicographically smaller than that of the baseline. Otherwise, the baseline is retained. So, after both compilations succeed, the selected result is therefore no worse than the matched baseline under $M$, at the expense of performing both compilations.

\subsection{Post-Routing Crosstalk-Aware Scheduling}
\label{subsec:crosstalk_method}

After routing, all 2Q gates act on adjacent physical qubits. Let $\mathcal{G}^{(2)}_\ell$ denote the set of 2Q gates scheduled in layer $\ell$. Motivated by prior work on crosstalk-aware scheduling~\cite{murali2020crosstalk}, now we define the modeled crosstalk cost as
\[
XT=\sum_{\ell}\sum_{\{g_i,g_j\}\subseteq\mathcal{G}^{(2)}_\ell}\chi(g_i,g_j),
\]
where $\chi(g_i,g_j)$ is the penalty associated with a pair of distinct 2Q gates scheduled in the same layer, which is given by
\[
\begin{aligned}
\chi(g_i,g_j)&=\beta\,\rho(d_{ij})\,[1+\mu_{ij}],
\mu_{ij}&=\min\!\left(0.5,\,10(e_i+e_j)\right).
\end{aligned}
\]

Here, $d_{ij}$ is the minimum shortest-path distance between the physical qubits involved in $g_i$ and $g_j$. The values of $\rho(d)$ are set to $1$ and $0.5$ correspond to the values of $d=1$ and $d=2$ respectively, and $\rho(d)=0$ otherwise. The terms $e_i$ and $e_j$ denote the corresponding backend gate-error rates, and $\beta=0.01$ is fixed throughout this study. Thus, only gate pairs at a distance of one or two contribute to $XT$.

The crosstalk-aware policy greedily adds feasible gates to a layer as long as the crosstalk cost does not increase. The cost-sensitive policy also accounts for the execution time of the layer and gate error. A gate is added to the current layer if the additional cost does not exceed the estimated cost of scheduling it in a separate layer.

Both policies operate on the same routed circuit without altering the qubit mapping or routing decisions. The crosstalk model accounts for the physical proximity of simultaneously scheduled gates and does not rely on hardware measurements of crosstalk.

\section{Experimental Setup}
\label{sec:methodology}

\subsection{Implementation Details}
\label{subsec:implementation}

We implement FARoS in Python~3.14.7 using Qiskit~2.5.2 and use SABRE~\cite{li2019tackling} as the physical routing engine. All compiler experiments were run on a 64-bit Windows system with an Intel Core i5-4570 processor at 3.20\,GHz and 12\,GB of RAM. To evaluate backend-aware gate selection within the staged compilation framework, we use a matched deterministic baseline with the same block construction and physical mapping information. For this purpose, we use the same logical circuit, initial logical (algorithmic)-to-physical mapping, routing method, optimization level, and transpiler seed. The baseline maintains the deterministic circuit order when several dependency-ready operations are available, whereas the backend-aware policy resolves competing ready operations using the score as specified in Section~\ref{sec:method}. In addition to that, we compare FARoS with conventional SABRE routing of the entire circuit. For the latter case, we use the same input circuit, initial mapping, coupling graph, and routing settings without dividing the circuit into blocks. We also include FARoS-Safe in the comparison.

Here, the input circuits are first lowered to the target one- and two-qubit gate basis, and then scheduling is performed on the resulting
dependency DAG, and the backend-aware selection is applied among ready two-qubit operations. For QASMBench, the circuits are lowered to the basis $\{\mathrm{id},R_z,\mathrm{SX},X,\mathrm{CX}\}$ using Qiskit with optimization level~1, without imposing hardware connectivity constraints, and the same lowered circuits are used by all compilation methods.

We use block size $b=2$ as the reference based on a preliminary study over $b\in\{1,2,4,8\}$. The effect of varying $b$ is examined separately in the experimental evaluation. Candidate evaluation uses a two-level lookahead
with future-interaction decay factor $\gamma=0.5$. The distance, future-interaction, two-qubit-error, and duration terms
are weighted by $1.0$, $0.5$, $0.25$, and $0.25$, respectively. These are the reference parameter values and are not tuned per benchmark. All routing experiments use SABRE with optimization level~0 and
transpiler seed~7. The experimental configuration is summarized in Table~\ref{tab:experimental_configuration}.

\begin{table}[t]
\centering
\caption{Reference experimental configuration.}
\label{tab:experimental_configuration}
\footnotesize
\begin{tabular}{lc}
    \hline
    \textbf{Parameter} & \textbf{Setting} \\
    \hline
    Python version & 3.14.7 \\
    Qiskit version & 2.5.2 \\
    Backend size & 27 and 64 qubits \\
    Backend seed & 12345 \\
    Router & SABRE, opt.~0, seed~7 \\
    Block capacity $b$ & 2 \\
    Lookahead $(K,\gamma)$ & $(2,0.5)$ \\
    Weights $(w_d,w_f,w_e,w_\tau)$ & $(1,.5,.25,.25)$ \\
    Timed repetitions & 4 \\
    \hline
\end{tabular}
\end{table}

\subsection{Evaluation Protocol}
\subsubsection{Benchmark Suites}
\label{subsec:benchmarks}

The initial compiler-level evaluation comprises two different set of benchmark populations. The first set is a controlled suite of 60 routing-sensitive cases generated from 5 interaction families, such as \emph{alternating-ladder}, \emph{ring-shift}, \emph{butterfly}, \emph{rotating-bipartite}, and \emph{random-matching}. We have three different circuit width(8, 12, and 16 qubits) of each family and each of them evaluated under four initial mappings(identity, reverse, physical shift, and seeded
random) which yield  $5\times3\times4=60$ cases. These circuits deliberately expose repeated scheduling points with multiple
dependency-ready two-qubit operations which allow us to study how alternative legal orderings interact with routing-integrated mapping changes.

We also evaluate FARoS on 15 circuits from QASMBench~\cite{li2023qasmbench}, with different width,4-27 qubits. Each circuit is evaluated under the same four initial mappings,
yielding a further 60 matched cases. FARoS and the deterministic baseline receive the same source circuit, initial mapping,
and routing configuration in every case. Together, the two suites provide 120 matched compilation cases.

The two benchmark suites are evaluated on a 27-qubit backend with a $3\times9$ coupling grid. Gate-error rates and durations are fixed for all compilation methods. To examine the performance of FARoS on larger circuits, we consider an additional suite of 26 circuits on a synthetic 64-qubit backend with an $8\times8$ coupling grid. The new benchmark suite comprises 14 random-matching circuits and 12 circuits implementing the quantum Fourier transform (QFT), GHZ-state preparation, the Bernstein--Vazirani algorithm, and ring-structured QAOA.

The random-matching circuits are generated using two circuit seeds, 24001 and 24002. We vary the circuit width over 8, 16, 32, and 64 qubits with eight interaction layers, and the number of interaction layers over 4, 8, 16, and 32 for 16-qubit circuits. The algorithmic circuits are instantiated at 8, 16, and 32 qubits. Each circuit is evaluated under identity and seeded random initial mappings, yielding 52 additional cases.

The extended compiler-level evaluation thus comprises 172 compilation cases from 56 circuit instances as summarized in Table~\ref{tab:benchmark_suites} and the results for the 27- and 64-qubit backends are reported separately.

We call a case \emph{effective} when FARoS makes at least one backend-aware scheduling decision that differs from the
deterministic baseline. Ineffective cases are included in the overall W/T/L counts but excluded
from mean compilation deltas, which measure FARoS when it changes the schedule. 

\begin{table}[t]
\centering
\caption{Benchmark suites used in our compilation experiments.}
\label{tab:benchmark_suites}
\footnotesize
\begin{tabular}{lcccc}
\hline
\textbf{Benchmark suite} & \textbf{Qubits} & \textbf{Circuits} & \textbf{Maps} & \textbf{Cases} \\
\hline
\multicolumn{5}{l}{\emph{27-qubit backend}} \\
Synthetic & 8--16 & 15 & 4 & 60 \\
QASMBench & 4--27 & 15 & 4 & 60 \\
\hline
\multicolumn{5}{l}{\emph{64-qubit backend}} \\
Random matching & 8--64 & 14 & 2 & 28 \\
QFT & 8--32 & 3 & 2 & 6 \\
GHZ & 8--32 & 3 & 2 & 6 \\
Bernstein--Vazirani & 8--32 & 3 & 2 & 6 \\
Ring QAOA & 8--32 & 3 & 2 & 6 \\
\hline
Total & & 56 & & 172 \\
\hline
\end{tabular}
\end{table}

\subsubsection{Parameter Sensitivity and Scalability}
\label{subsec:sensitivity_setup}

We repeat the compilation experiments on the original 120 cases for $b\in\{1,2,4,8\}$ to study the effect of chosen block size. For each comparison, FARoS and the staged baseline use the same block size, whereas for block construction with $b=1$ cases, candidate routing is omitted as described in Section~\ref{subsec:candidate_evaluation}.

We further examine the sensitivity of FARoS to the scheduling weights by varying one weight at a time while keeping the remaining weights fixed. Each weight is halved, doubled, and set to zero relative to its reference value, and we also consider a distance-only score. Setting a weight to zero removes the corresponding term from the scheduling score but it does not alter the eligibility criteria and tie-breaking rules.

Scalability is evaluated using the additional benchmark suite by varying the circuit width and the number of input 2Q gates. For runtime measurements, each compilation is repeated four times following a warm-up run. We use the median runtime of each case and report the mean of these medians across the corresponding benchmark population.

\subsubsection{Real-Hardware Validation}
\label{subsec:hardware_methodology}

We evaluate three preselected cases (H1-H3) on the IBM \texttt{ibm\_kingston} (Programmable qubits: 156 and Physical qubits: 332) backend using Qiskit~2.5.2 and \texttt{qiskit-ibm-runtime}~0.49.0. The cases were selected before the final hardware runs and for each case, the baseline
and FARoS circuits were compiled beforehand and then kept unchanged. The measured results were not used to recompile,
reroute, optimize, or reselect the circuits. Each circuit was executed with 2000 shots.

For each circuit, we compare the measured output distribution $p$ with the corresponding ideal distribution $q$ using Hellinger fidelity~\cite{javadi2024quantum}, defined as
\[
F_H(p,q)=\left(\sum_x\sqrt{p_xq_x}\right)^2,
\]
and total variation distance (TVD)~\cite{ferracin2021experimental}, given by
\[
\operatorname{TVD}(p,q)=\frac{1}{2}\sum_x|p_x-q_x|,
\]
where $x$ denotes a measurement outcome. Higher fidelity and lower TVD means the outcome is close to the ideal distribution. For each case, we report
\[
\Delta F_H=F_H^{\mathrm{FARoS}}-F_H^{\mathrm{base}},
\]
where positive values favor FARoS.

We estimate the uncertainty in $\Delta F_H$ using 20,000 multinomial bootstrap samples with random seed~2027 and report 95\% confidence intervals. These intervals account for finite-shot variation only and do not account for calibration drift or other temporal variations in the hardware. 

\subsection{Metrics and Aggregation}
\label{subsec:metrics}

We report routed two-qubit count, SWAP gate count, cumulative routed-block depth, total gate count, effective scheduling interventions, and the final algorithmic-to-physical qubit mapping. Routed two-qubit count is the primary metric here. For the staged compilation methods, depth is computed as the sum of the depths of the individual routed blocks. This quantity differs from the circuit depth reported by conventional SABRE, so it is not used for a direct depth comparison with SABRE.

For a routing metric $X$, we use $\Delta X=X_{\mathrm{FARoS}}-X_{\mathrm{base}}$; hence, negative values indicate improvement. Mean deltas and win rates are reported over effective cases unless stated otherwise. The aggregate reduction in routed 2Q count is computed as
\[
r_{2Q}=100\left(1-\frac{\sum_c N_{2Q}^{\mathrm{FARoS}}(c)}
{\sum_c N_{2Q}^{\mathrm{base}}(c)}\right),
\]
where $c$ indexes the compilation cases in the corresponding benchmark population.

We also report compilation runtime and the number of routing-engine invocations. Runtime is measured from the prepared input circuit, backend, and initial mapping to the computation of the routing metrics. Here few parameters like circuit loading, lowering, backend construction, validation, and file operations are excluded for the runtime calculation.

\subsection{Setup for Crosstalk-aware Scheduling }
\label{subsec:crosstalk_setup}

For post-routing study, we use the same 15 QASMBench circuits of Section~\ref{subsec:benchmarks}. Each circuit is transpiled once to the same 27-qubit backend and the same parameters(physical circuit, gate durations, and error rates) is used.

We compare ASAP and ALAP with the crosstalk-aware and cost-sensitive policies of Section~\ref{subsec:crosstalk_method}. Metrics like depth, accumulated gate error, and modeled crosstalk are reported relative to ASAP. Here, scheduling runtime excludes transpilation process.

\section{Evaluation}
\label{Evaluation}

\subsection{Overall Compilation Results}
\label{subsec:overall_results}


\begin{table}[t]
\centering
\caption{Aggregate routed 2Q count and compilation runtime for the four compilation methods.}
\label{tab:overall_comparison}
\footnotesize
\begin{tabular}{lrr}
\toprule
\textbf{Method} & \textbf{\# Routed 2Q} & \textbf{Runtime (s)} \\
\midrule
\multicolumn{3}{l}{\emph{27-qubit backend (120 cases)}} \\
SABRE           & 25,040 & 0.0080 \\
Staged baseline & 32,345 & 0.2339 \\
FARoS           & 28,577 & 0.5558 \\
FARoS-Safe      & 28,406 & 0.7880 \\
\midrule
\multicolumn{3}{l}{\emph{64-qubit backend (52 cases)}} \\
SABRE           & 38,308 & 0.0145 \\
Staged baseline & 46,177 & 0.8888 \\
FARoS           & 44,308 & 1.8598 \\
FARoS-Safe      & 44,203 & 2.7618 \\
\bottomrule
\end{tabular}
\end{table}

Table~\ref{tab:overall_comparison} compares FARoS and FARoS-Safe with the staged baseline and conventional SABRE. Across the original 120 cases, FARoS reduces the aggregate routed 2Q count by 11.65\% and the cumulative block depth by 2.80\% relative to the staged baseline. The reductions in routed 2Q count are 19.87\% and 1.79\% for the synthetic and QASMBench suites, respectively. For the additional 52 cases, the aggregate reductions in routed 2Q count and cumulative block depth are 4.05\% and 3.93\%, respectively.

Conventional SABRE, however, produces fewer routed 2Q gates and requires considerably less compilation time on both benchmark suites. Thus, the improvement obtained by FARoS is with respect to the matched staged baseline rather than conventional whole-circuit routing.


\begin{table*}[!t]
\centering
\caption{Compilation results for the additional 52 cases on the 64-qubit backend. \\Gate counts are summed over all cases in each benchmark family.}
\label{tab:extended_results}
\small
\setlength{\tabcolsep}{5pt}
\begin{tabular}{lrrrrrrr}
\toprule
\textbf{Benchmark family} & \textbf{Cases} & \textbf{Effective} &
\textbf{W/T/L} & \textbf{Baseline 2Q} & \textbf{FARoS 2Q} &
$\boldsymbol{r_{2Q}}$ (\%) & \textbf{Depth redn. (\%)} \\
\midrule
Random matching    & 28 & 28 & 24/0/4  & 30,722 & 28,949 & 5.77 & 7.25 \\
QFT                &  6 &  6 & 5/0/1   & 11,180 & 11,084 & 0.86 & $-0.14$ \\
GHZ                &  6 &  0 & 0/6/0   &    838 &    838 & 0.00 & 0.00 \\
Bernstein--Vazirani & 6 &  0 & 0/6/0   &    557 &    557 & 0.00 & 0.00 \\
Ring QAOA          &  6 &  0 & 0/6/0   &  2,880 &  2,880 & 0.00 & 0.00 \\
\midrule
Combined           & 52 & 34 & 29/18/5 & 46,177 & 44,308 & 4.05 & 3.93 \\
\bottomrule
\end{tabular}
\end{table*}

\begin{table*}[!t]
\centering
\caption{Compiler-level results over the controlled synthetic and QASMBench suites. \\Mean compilation deltas are computed
over effective cases. Negative values indicate improvement over the matched deterministic baseline.}
\label{tab:FARoS_results}
\small
\setlength{\tabcolsep}{7pt}
\begin{tabular}{lrrrrrrr}
\toprule
\textbf{Population}
& \textbf{Cases}
& \textbf{Effective}
& \textbf{W/T/L}
& \textbf{Win Rate}
& $\boldsymbol{\overline{\Delta N}_{\mathrm{SWAP}}}$
& $\boldsymbol{\overline{\Delta N}_{2Q}}$
& $\boldsymbol{\overline{\Delta D}}$ \\
\midrule
Synthetic
& 60 & 60 & 49/0/11 & 81.7\%
& $-19.47$ & $-58.40$ & $-5.65$ \\

QASMBench
& 60 & 36 & 28/24/8 & 77.8\%
& $-2.44$ & $-7.33$ & $-18.17$ \\

Combined
& 120 & 96 & \textbf{77/24/19} & \textbf{80.2\%}
& $\mathbf{-13.08}$ & $\mathbf{-39.25}$ & $\mathbf{-10.34}$ \\
\bottomrule
\end{tabular}
\end{table*}

Table~\ref{tab:extended_results} summarizes the results for the additional benchmark suite. FARoS is effective in 34 of the 52 cases and improves the baseline in 29 of them. The random-matching circuits show the largest aggregate reduction in routed 2Q count (5.77\%), with improvements in 24 of the 28 cases. For QFT, the routed 2Q count decreases by 0.86\%, with a slight increase in cumulative block depth. No effective scheduling intervention occurs for the GHZ, Bernstein--Vazirani, and ring QAOA circuits considered here. These results show that the benefit of FARoS depends on the scheduling alternatives available in the circuit rather than its size alone.

Table~\ref{tab:FARoS_results} summarizes the compiler-level results over the 120 matched cases. FARoS is effective in
96 cases and improves the baseline in 77 of them, corresponding to an effective-case win rate of 80.2\%. Across the effective cases, FARoS reduces SWAP count, routed two-qubit count, and depth by 13.08, 39.25, and 10.34 on average, respectively. Over the complete set of cases, the outcome is 77 wins, 24 ties, and 19 losses (indicated under column W/T/L).
\begin{figure}[H]
    \centering
    \includegraphics[width=\columnwidth]{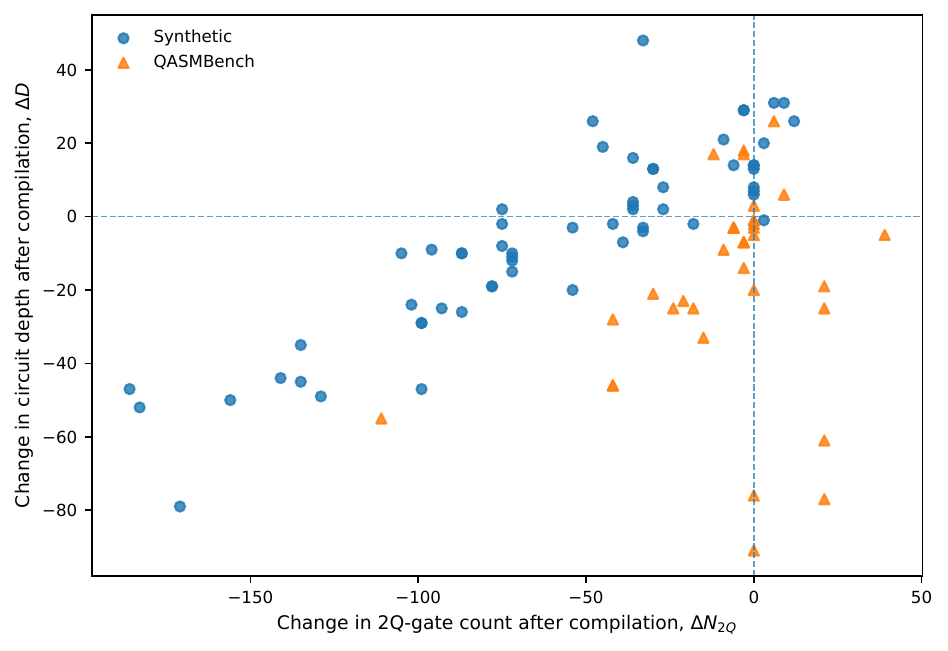}    
    \caption{Per-case compilation changes over the 96 effective cases. Each point represents one circuit--layout pair relative to its matched deterministic baseline. Negative values indicate reductions in routed 2Q count and cumulative routed-block depth, denoted by $\Delta D$. Marker type distinguishes the synthetic and QASMBench suites.}
    \label{fig:compiler_scatter}
\end{figure}

Fig.~\ref{fig:compiler_scatter} shows the case-level compilation changes for the 96 effective cases. The controlled suite generally
shows larger reductions in routed two-qubit count, whereas QASMBench shows stronger depth reductions when FARoS
intervenes. Several cases improve one metric but not the other, indicating that routing overhead and depth capture
different effects of the scheduling decision. The 24 QASMBench ties correspond to cases with no effective intervention.

Detailed benchmark-level results for the original synthetic and QASMBench suites are presented in Appendix A.

\begin{table*}[!t]
\centering
\caption{FARoS-Safe loss-prevention results.}
\label{tab:FARoS_safe}
\small
\setlength{\tabcolsep}{8pt}
\begin{tabular}{lcccc}
\toprule
\textbf{Population} & \textbf{FARoS W/T/L} & \textbf{FARoS-Safe W/T/L} & \textbf{Wins Retained} & \textbf{Losses Prevented} \\
\midrule
Synthetic        & 49/0/11   & 49/11/0  & 49/49   & 11/11 \\
QASMBench        & 28/24/8   & 28/32/0  & 28/28   & 8/8 \\
Original suite   & 77/24/19  & 77/43/0  & 77/77   & 19/19 \\
Additional suite & 29/18/5   & 29/23/0  & 29/29   & 5/5 \\
\midrule
Combined & 106/42/24 & \textbf{106/66/0} & \textbf{106/106} & \textbf{24/24} \\
\bottomrule
\end{tabular}
\end{table*}


\subsection{Effect of Routing-Integrated Mapping Updates}
\label{subsec:feedback_effect}

Across the original 120 cases, backend-aware selection makes 3,537 effective scheduling interventions, including 2,181 on the controlled suite and
1,356 on QASMBench. On the controlled suite, these decisions lead to a different final mapping in 50 of 60 cases. QASMBench
is more selective. It has been observed that some circuits expose competing ready two-qubit operations without producing an intervention because
their backend-aware costs do not distinguish the candidates. Thus, scheduling freedom alone does not imply that changing
the ready-operation order will alter the routing trajectory.

The block size determines how frequently the physical mapping is updated during compilation. Smaller blocks allow more frequent mapping updates, whereas larger blocks provide the router with more operations at a time. The effect of block size on routing quality and compilation runtime is examined in Section~\ref{subsec:block_capacity_results}.
\begin{figure*}[!t]
\centering
\begin{minipage}[t]{0.40\textwidth}
    \centering
    \includegraphics[width=\linewidth]{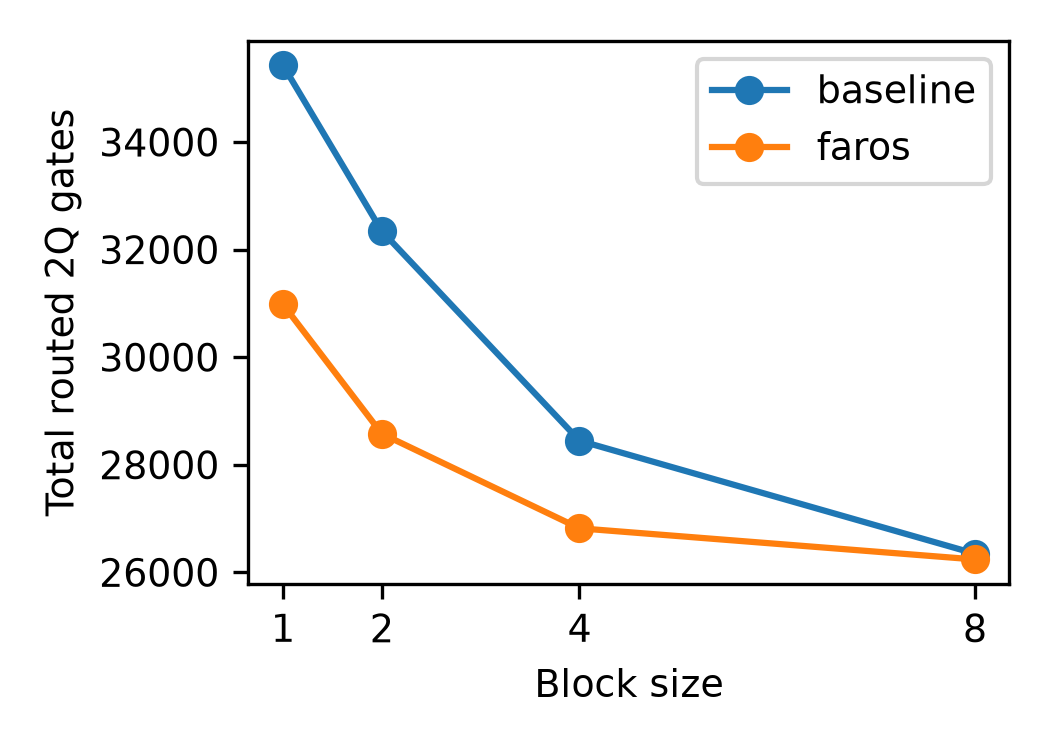}
    \centerline{(a)}
\end{minipage}
\hfill
\begin{minipage}[t]{0.40\textwidth}
    \centering
    \includegraphics[width=\linewidth]{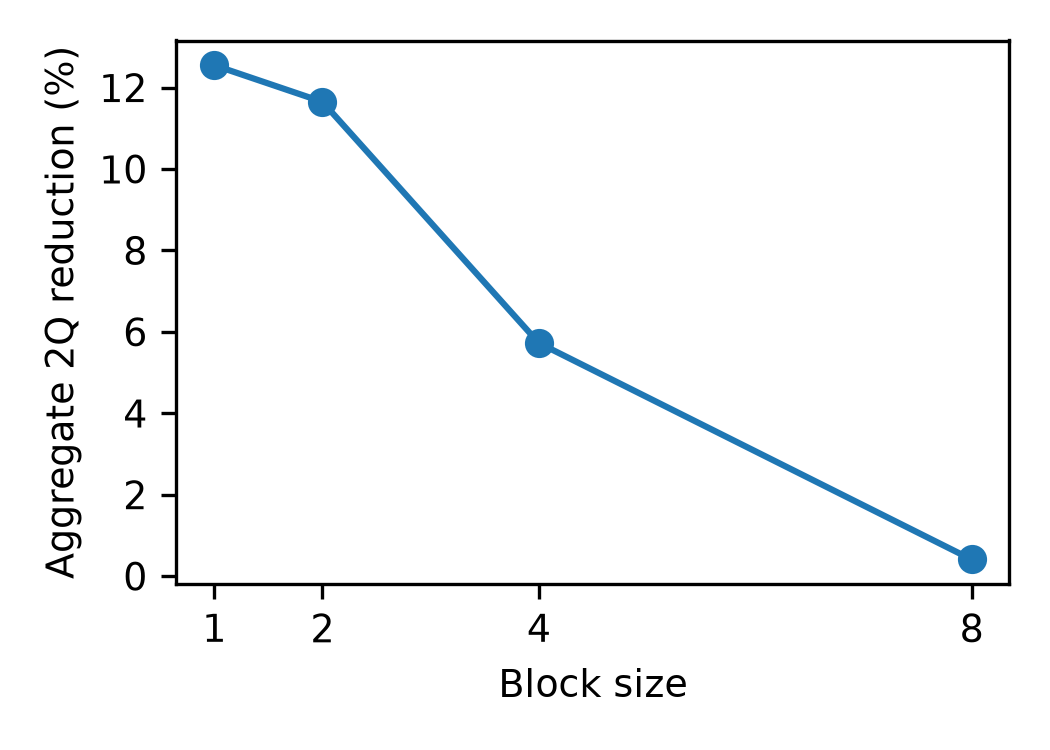}
    \centerline{(b)}
\end{minipage}
\caption{Effect of block capacity on the original 120 compilation cases: (a) aggregate routed 2Q count and (b) percentage reduction relative to the matched staged baseline.}
\label{fig:block_capacity}
\end{figure*}

\subsection{FARoS-Safe Loss Prevention}

Table~\ref{tab:FARoS_safe} shows that FARoS-Safe retains all 77 improvements on the original benchmark suite while replacing the 19 losses with the matched baseline. For the additional benchmark suite, all 29 improvements are retained and the 5 losses are prevented. Across the two suites, FARoS-Safe yields 106 wins, 66 ties, and no losses under the routing metric defined in Section~\ref{subsec:faros_safe}.


\begin{figure*}[!t]
\centering
\begin{minipage}[t]{0.40\textwidth}
    \centering
    \includegraphics[width=\linewidth]{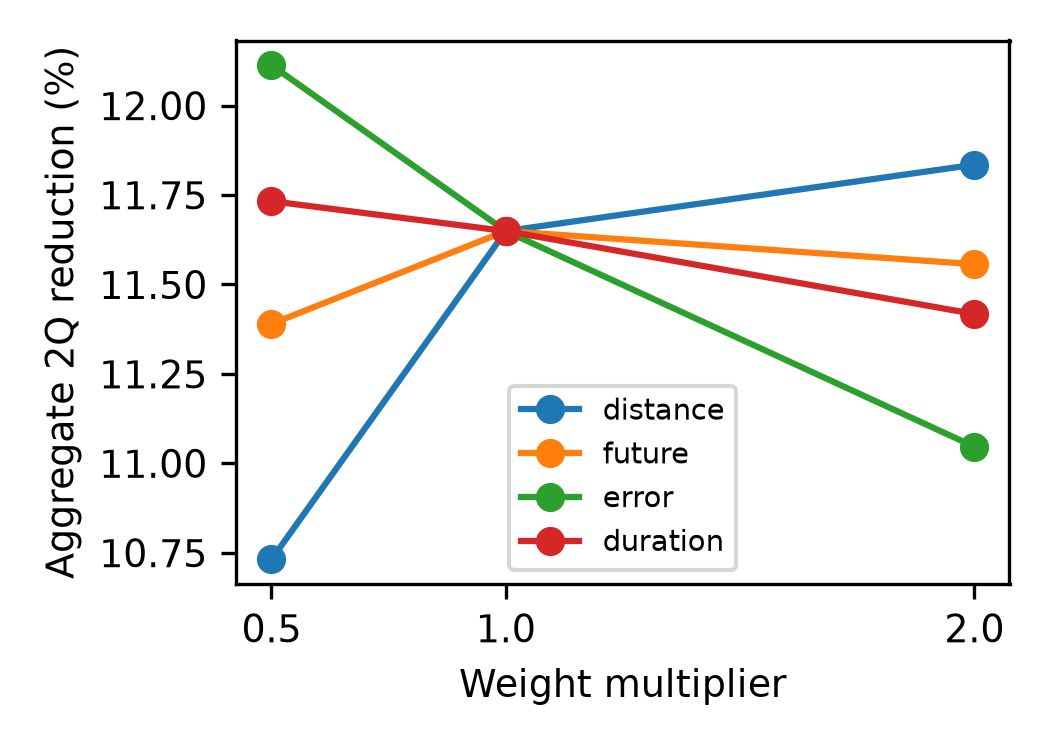}
    \centerline{(a)}
\end{minipage}
\hfill
\begin{minipage}[t]{0.40\textwidth}
    \centering
    \includegraphics[width=\linewidth]{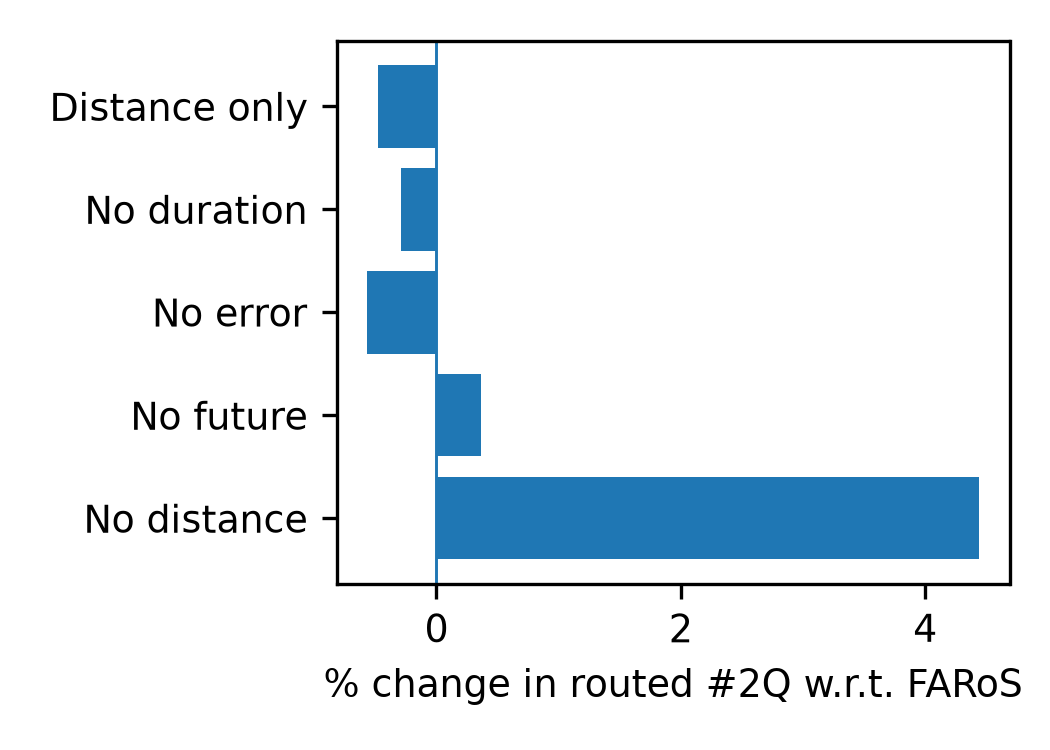}
    \centerline{(b)}
\end{minipage}
\caption{FARoS sensitivity to (a) score weights and (b) score-term ablation.}
\label{fig:weight_sensitivity}
\end{figure*}

\newpage
\subsection{Effect of Block Capacity}
\label{subsec:block_capacity_results}

Fig.~\ref{fig:block_capacity} shows the effect of block capacity on routing quality. As $b$ increases from 1 to 8, the aggregate routed 2Q count decreases for both FARoS and the staged baseline. However, the relative reduction obtained by FARoS decreases from 12.55\% at $b=1$ to 0.41\% at $b=8$. For the reference setting $b=2$, FARoS reduces the routed 2Q count by 11.65\% and the cumulative block depth by 2.80\%. For $b=4$ and $b=8$, the cumulative block depth is slightly higher than that of the corresponding staged baseline.

The number of completed-block routing calls decreases from 10,312 at $b=1$ to 1,332 at $b=8$, while the total number of FARoS routing calls decreases from 13,022 to 8,838. The corresponding mean compilation runtime decreases from 0.5424\,s to 0.4047\,s. Note that candidate routing is omitted for direct block construction at $b=1$. Smaller blocks allow more frequent mapping updates, but they restrict the number of operations available to the router. These results characterize the trade-off associated with block capacity; we retain $b=2$ as the reference setting. The detailed compilation results for all four block capacities are given in Appendix B.




\begin{figure}[!t]
\centering
\includegraphics[width=\columnwidth]{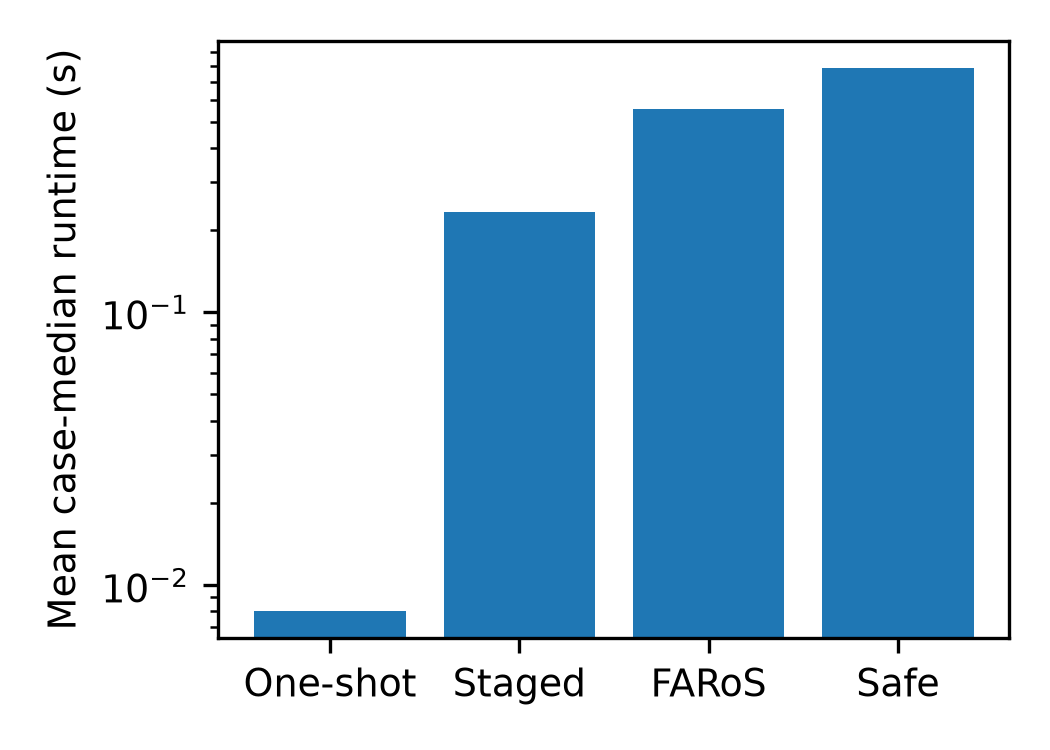}
\caption{Mean compilation runtime of the four compilation methods on the original 120 cases. One-shot denotes conventional SABRE, Staged denotes the matched staged baseline, and Safe denotes FARoS-Safe.}
\label{fig:runtime_comparison}
\end{figure}

\begin{figure*}[!t]
\centering
\begin{minipage}[t]{0.40\textwidth}
    \centering
    \includegraphics[width=\linewidth]{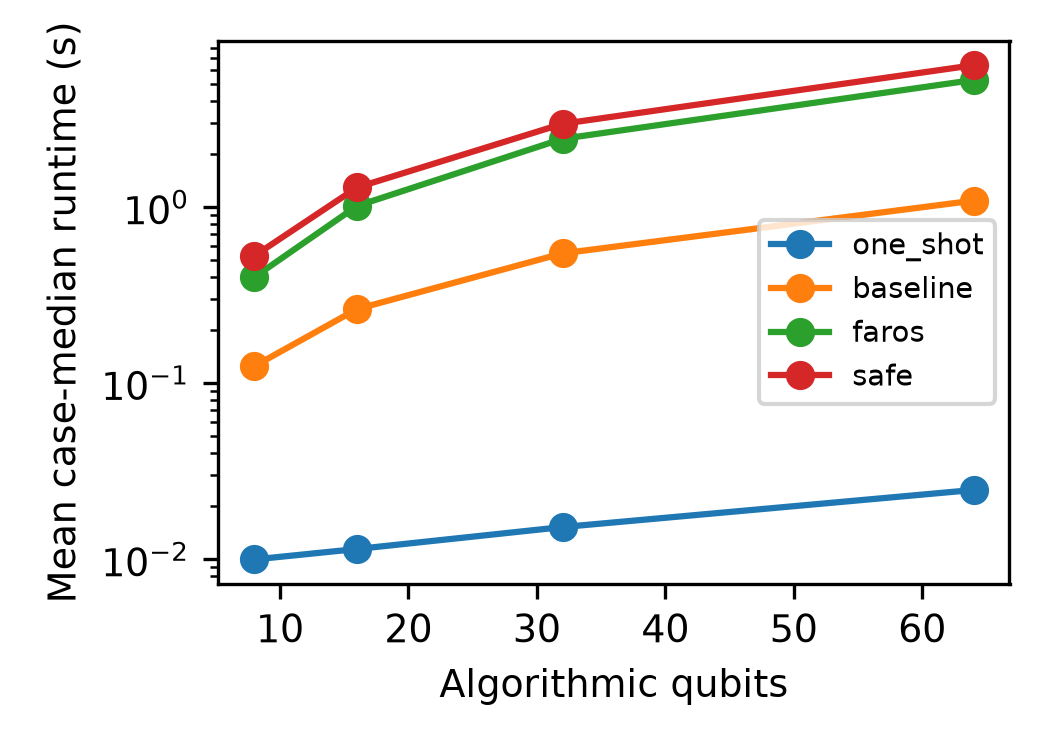}
    \centerline{(a)}
\end{minipage}
\hfill
\begin{minipage}[t]{0.40\textwidth}
    \centering
    \includegraphics[width=\linewidth]{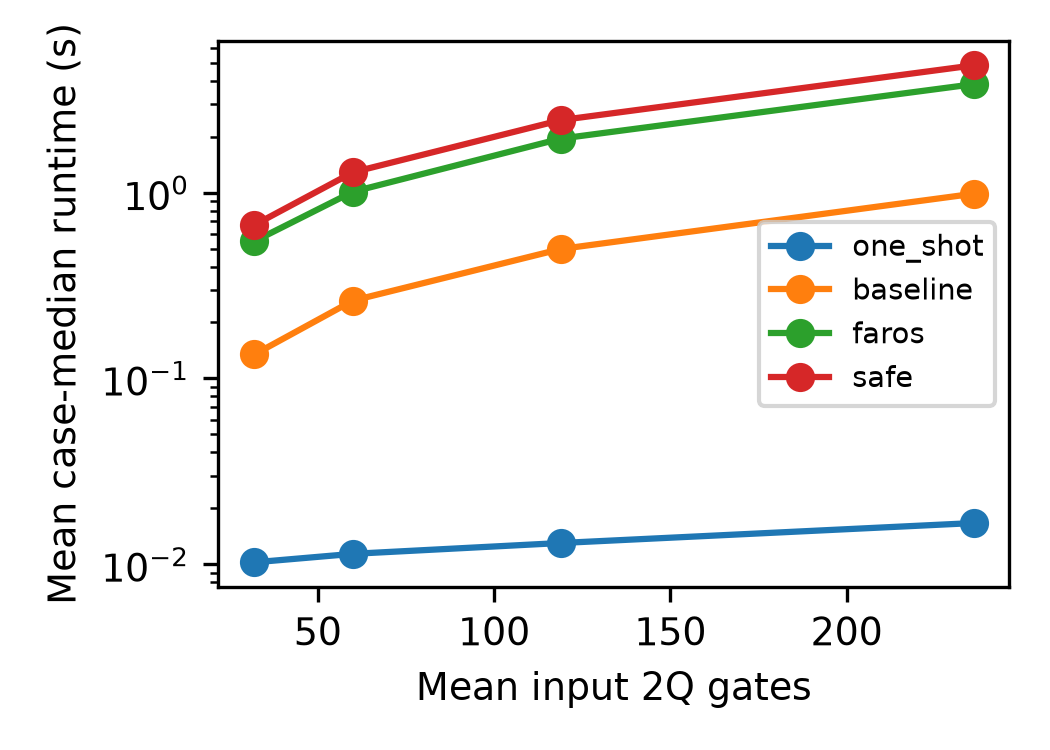}
    \centerline{(b)}
\end{minipage}
\caption{Compilation runtime for random-matching circuits on the 64-qubit backend: (a) varying circuit width with eight interaction layers and (b) varying the input 2Q count for 16-qubit circuits.}
\label{fig:compilation_scalability}
\end{figure*}

\subsection{Sensitivity to Scheduling Weights}
\label{subsec:weight_results}

Fig.~\ref{fig:weight_sensitivity}(a) shows the aggregate reduction relative to the staged baseline for different multipliers of the four scheduling weights. Halving the distance weight decreases the aggregate 2Q reduction from 11.65\% to 10.73\%, whereas doubling it increases the reduction to 11.83\%. The changes observed for the other three weights are negligible as they exhibit smaller variations in the aggregate 2Q reduction.

Fig.~\ref{fig:weight_sensitivity}(b) shows the percentage change relative to the reference FARoS configuration when individual terms are removed from the scheduling score. Without the distance term, the routed 2Q count increases by 4.44\% relative to the reference FARoS configuration. The aggregate reduction over the staged baseline decreases to 7.73\%. Removing the lookahead, gate-error, and duration terms yields aggregate reductions of 11.32\%, 12.15\%, and 11.91\%, respectively. A distance-only score yields a reduction of 12.08\%.

These results indicate that physical distance has a considerable influence on the routing decisions. The remaining terms do not necessarily improve the routed 2Q count individually. In particular, the reference weights are not established as optimal. The zero-weight experiments remove the corresponding terms from the score while retaining them in the candidate eligibility and tie-breaking rules. The complete results for the individual weight variations and the distance-only configuration are given in Appendix C.



\subsection{Compilation Runtime and Scalability}
\label{subsec:runtime_results}

Fig.~\ref{fig:runtime_comparison} compares the compilation runtimes of the four methods. As reported in Table~\ref{tab:overall_comparison}, FARoS requires 2.38 and 2.09 times the mean runtime of the staged baseline on the original and additional benchmark suites, respectively. Conventional SABRE requires substantially less compilation time because the circuit is routed without repeated blockwise routing and candidate evaluation.

For the original 120 cases, FARoS makes 5,176 completed-block routing calls and 7,524 candidate-routing calls, whereas the staged baseline makes only 5,176 routing calls. For the additional 52 cases, FARoS makes 5,494 completed-block routing calls and 5,646 candidate-routing calls. FARoS-Safe requires additional compilation time as both FARoS and the staged baseline are executed.

For the 96 effective cases in the original suite, the mean runtime increases from 0.2504\,s for the staged baseline to 0.6515\,s for FARoS. For the remaining 24 cases, the corresponding runtimes are 0.1680\,s and 0.1729\,s. Only 20 candidate-routing calls are made across these 24 cases. Thus, most of the additional compilation time is associated with cases in which FARoS changes the scheduling order.

Fig.~\ref{fig:compilation_scalability}(a) shows the runtime as the circuit width increases from 8 to 64 qubits. The mean compilation runtime increases from 0.1243\,s to 1.0828\,s for the staged baseline and from 0.3980\,s to 5.2484\,s for FARoS.

Fig.~\ref{fig:compilation_scalability}(b) shows the corresponding results for 16-qubit circuits with increasing input 2Q count. As the mean input 2Q count increases from 32 to 236, the mean FARoS runtime increases from 0.5468\,s to 3.8310\,s. The additional cost of FARoS becomes more apparent for larger circuits. These results describe the observed runtime growth over the range of circuits considered here.

\begin{table}[!t]
\centering
\caption{Post-routing scheduling results on QASMBench. Changes are relative to ASAP; negative values indicate reductions.}
\label{tab:crosstalk_results}
\footnotesize
\setlength{\tabcolsep}{3.5pt}
\begin{tabular}{lrrrr}
\hline
\textbf{Policy} &
\textbf{$\Delta$Depth} &
\textbf{$\Delta$Err.} &
\textbf{$\Delta XT$} &
\textbf{Sched. Runtime (s)} \\
\hline
ASAP              & 0.00\%   & 0.00\%   & 0.00\%   & 0.0305 \\
ALAP              & 0.00\%   & +0.35\%  & +5.11\%  & 16.7265 \\
Crosstalk-aware   & +13.99\% & -37.73\% & -80.00\% & 0.2375 \\
Cost-sensitive    & +1.26\%  & -2.47\%  & -9.05\%  & 0.2906 \\
\hline
\multicolumn{5}{l}{\scriptsize $\Delta XT$: modeled-crosstalk change relative to ASAP.}
\end{tabular}
\end{table}


\subsection{Results for our Crosstalk-Aware Scheduling }

Table~\ref{tab:crosstalk_results} summarizes the post-routing scheduling tradeoff. The crosstalk-aware policy reduces the
modeled crosstalk cost by 80.00\% and accumulated gate error by 37.73\%, with a mean depth increase of 13.99\%. This shows that aggressive crosstalk reduction can come at the cost of reduced scheduling parallelism.

The cost-sensitive policy provides a more balanced result, reducing modeled crosstalk by 9.05\% and accumulated gate error
by 2.47\% while increasing depth by only 1.26\% on average. This indicates that crosstalk can be reduced with substantially
smaller scheduling overhead when depth and gate error are considered together.

\subsection{Real-Hardware Results}

\begin{figure*}[!t]
    \centering
    \includegraphics[width=0.74\textwidth]{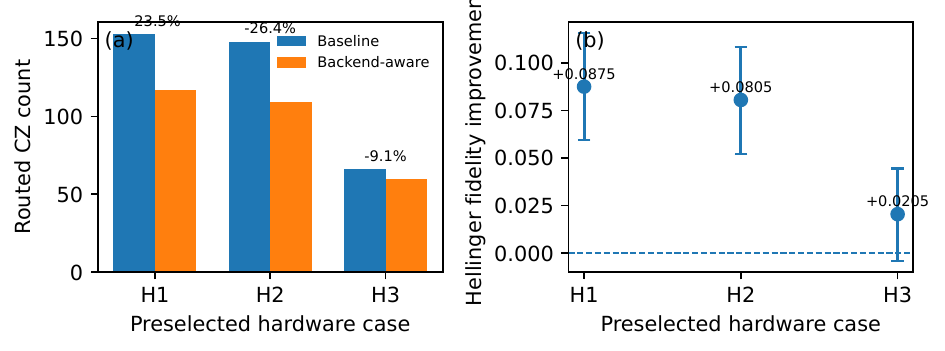}
    \caption{Real-hardware validation on three preselected IBM cases. 
    (a) Routed CZ count for the matched baseline and FARoS. 
    (b) Change in Hellinger fidelity, $\Delta F_H$, with 95\% finite-shot bootstrap confidence intervals; positive values favor FARoS.}
    \label{fig:hardware_results}
\end{figure*}

Figure~\ref{fig:hardware_results} and Table~\ref{tab:hardware_results} summarize the hardware results. Routed CZ count
decreases by 23.5\%, 26.4\%, and 9.1\% for H1--H3, while Hellinger fidelity improves and TVD decreases in all three cases.
The 95\% bootstrap intervals for $\Delta F_H$ exclude zero for H1 and H2, while H3 remains inconclusive. For H2, we observe the fidelity improvement with reduction in CZ count despite a slight increase in circuit depth which illustrates that the two compilation metrics need not improve together.
\begin{table*}[!t]
\centering
\caption{IBM hardware validation results.}
\label{tab:hardware_results}
\small
\setlength{\tabcolsep}{4pt}
\begin{tabular}{lccccccc}
\toprule
\textbf{Case} & \textbf{Qubits} & \textbf{CZ Count} & \textbf{CZ Redn.} & \textbf{Depth} & \textbf{Hellinger Fidelity} & $\boldsymbol{\Delta F_H}$ \textbf{[95\% CI]} & \textbf{TVD} \\
\midrule
H1 & 6 & $153\rightarrow117$ & 23.5\% & $285\rightarrow227$ & $0.6730\rightarrow0.7605$ & $+0.0875$ [0.0595, 0.1155] & $0.3270\rightarrow0.2395$ \\
H2 & 8 & $148\rightarrow109$ & 26.4\% & $198\rightarrow203$ & $0.6675\rightarrow0.7480$ & $+0.0805$ [0.0520, 0.1085] & $0.3325\rightarrow0.2520$ \\
H3 & 6 & $66\rightarrow60$   & 9.1\%  & $119\rightarrow116$ & $0.8035\rightarrow0.8240$ & $+0.0205$ [$-0.0040$, 0.0445] & $0.1965\rightarrow0.1760$ \\
\bottomrule
\end{tabular}
\end{table*}

\FloatBarrier

\section{Conclusion}

We presented FARoS, a feedforward-aware scheduling framework that uses routing-integrated changes in the algorithmic-to-physical qubit mapping to guide subsequent scheduling decisions. By interleaving backend-aware scheduling with blockwise physical routing, the mapping information from one routing block influences the selection of subsequent dependency-ready gates. Across 172 matched compilation cases compared with the staged baseline, FARoS improves in 106 cases, with aggregate reductions in routed 2Q count of 11.65\% and 4.05\% on the 27- and 64-qubit backends, respectively. FARoS-Safe retains all 106 improvements while eliminating the 24 observed losses under the selected lexicographic routing metric. The additional experiments show that the benefit of FARoS depends on the circuit structure, block capacity, and scheduling weights. However, conventional SABRE achieves lower aggregate routed 2Q counts and shorter compilation times on both benchmark suites.

The results also show that routing overhead, circuit depth, and backend-dependent cost need not improve together. The post-routing study makes this trade-off, where we observed stronger reduction in modeled crosstalk can increase circuit depth, whereas the cost-sensitive policy achieves a smaller reduction in crosstalk with little increase in depth. On three preselected IBM hardware cases, FARoS reduces the routed CZ count by 9.1--26.4\% and improves the Hellinger-fidelity, and the improvements in two cases supported by 95\% finite-shot bootstrap confidence intervals. Future work will investigate adaptive block construction, methods to reduce compilation overhead, and more accurate models of hardware noise.

\clearpage
\bibliographystyle{IEEEtran}
\bibliography{reference}


\onecolumn
\appendices

\section{Detailed Benchmark Results}
\label{app:benchmark_results}


\begin{multicols}{2}
Table~\ref{tab:supp_synthetic} shows the benchmark-level results for the synthetic suite across the four initial mappings. On the synthetic suite, the strongest reductions occur for the larger butterfly and
random-matching instances, where all four mappings improve and the reduction in routed two-qubit overhead reaches more than
100 gates in several cases. The smaller alternating-ladder and ring-shift instances are more difficult and account for many
of the observed regressions.
\end{multicols}

\begin{table}[H]
\centering
\caption{Benchmark-level results on the synthetic suite across four initial mappings. Mean compilation deltas are computed over effective cases, with $\Delta D$ denoting the change in cumulative routed-block depth.}
\label{tab:supp_synthetic}
\scriptsize
\setlength{\tabcolsep}{3.5pt}
\renewcommand{\arraystretch}{1.08}
\begin{tabular}{lccccrrrrc}
\toprule
\textbf{Benchmark}
& \textbf{Qubits}
& \textbf{Input 2Q}
& \textbf{Effective/4}
& \textbf{FARoS W/T/L}
& $\boldsymbol{\overline{\Delta N}_{\mathrm{SWAP}}}$
& $\boldsymbol{\overline{\Delta N}_{2Q}}$
& $\boldsymbol{\overline{\Delta D}}$
& \textbf{Interventions}
& \textbf{Safe W/T/L} \\
\midrule

\texttt{alternating\_ladder\_n8}
& 8 & 28 & 4 & W0/T0/L4
& $+1.00$ & $+3.00$ & $+11.75$ & 58
& W0/T4/L0 \\

\texttt{alternating\_ladder\_n12}
& 12 & 44 & 4 & W3/T0/L1
& $-14.50$ & $-43.50$ & $+2.25$ & 128
& W3/T1/L0 \\

\texttt{alternating\_ladder\_n16}
& 16 & 60 & 4 & W4/T0/L0
& $-21.75$ & $-65.25$ & $-12.50$ & 180
& W4/T0/L0 \\

\midrule

\texttt{butterfly\_n8}
& 8 & 36 & 4 & W4/T0/L0
& $-18.75$ & $-56.25$ & $-6.50$ & 75
& W4/T0/L0 \\

\texttt{butterfly\_n12}
& 12 & 48 & 4 & W4/T0/L0
& $-19.00$ & $-57.00$ & $-4.00$ & 137
& W4/T0/L0 \\

\texttt{butterfly\_n16}
& 16 & 72 & 4 & W4/T0/L0
& $-42.00$ & $-126.00$ & $-35.25$ & 219
& W4/T0/L0 \\

\midrule

\texttt{random\_matching\_n8}
& 8 & 40 & 4 & W4/T0/L0
& $-23.00$ & $-69.00$ & $-16.75$ & 93
& W4/T0/L0 \\

\texttt{random\_matching\_n12}
& 12 & 60 & 4 & W4/T0/L0
& $-28.50$ & $-85.50$ & $-10.50$ & 175
& W4/T0/L0 \\

\texttt{random\_matching\_n16}
& 16 & 80 & 4 & W4/T0/L0
& $-40.00$ & $-120.00$ & $-18.75$ & 246
& W4/T0/L0 \\

\midrule

\texttt{ring\_shift\_n8}
& 8 & 32 & 4 & W0/T0/L4
& $+0.25$ & $+0.75$ & $+15.25$ & 91
& W0/T4/L0 \\

\texttt{ring\_shift\_n12}
& 12 & 48 & 4 & W3/T0/L1
& $-13.50$ & $-40.50$ & $+1.50$ & 154
& W3/T1/L0 \\

\texttt{ring\_shift\_n16}
& 16 & 64 & 4 & W4/T0/L0
& $-15.00$ & $-45.00$ & $+2.00$ & 216
& W4/T0/L0 \\

\midrule

\texttt{rotating\_bipartite\_n8}
& 8 & 32 & 4 & W4/T0/L0
& $-8.75$ & $-26.25$ & $+8.25$ & 68
& W4/T0/L0 \\

\texttt{rotating\_bipartite\_n12}
& 12 & 48 & 4 & W3/T0/L1
& $-29.25$ & $-87.75$ & $-27.25$ & 139
& W3/T1/L0 \\

\texttt{rotating\_bipartite\_n16}
& 16 & 64 & 4 & W4/T0/L0
& $-19.25$ & $-57.75$ & $+5.75$ & 202
& W4/T0/L0 \\

\bottomrule
\end{tabular}
\end{table}

\begin{multicols}{2}
The QASMBench results in Table~\ref{tab:supp_qasmbench} are more selective. Several circuits, including \texttt{qec\_en}, \texttt{adder}, \texttt{bv},
\texttt{cat\_state}, and \texttt{sat}, trigger no effective FARoS intervention and therefore remain identical to the
baseline under all four mappings. Other workloads, such as \texttt{qaoa}, \texttt{qec9xz}, and \texttt{wstate}, expose
routing-sensitive scheduling choices and benefit consistently across multiple layouts. This variation indicates that
dependency-level scheduling freedom alone is not sufficient; an effective intervention also requires the ready operations
to differ meaningfully under the current physical mapping.

\end{multicols}

\begin{table}[H]
\centering
\caption{Benchmark-level results on QASMBench across four initial mappings. Mean compilation deltas are computed over effective cases, with $\Delta D$ denoting the change in cumulative routed-block depth.}
\label{tab:supp_qasmbench}
\scriptsize
\setlength{\tabcolsep}{3.5pt}
\renewcommand{\arraystretch}{1.08}
\begin{tabular}{lccccrrrrc}
\toprule
\textbf{Benchmark}
& \textbf{Qubits}
& \textbf{Input 2Q}
& \textbf{Effective/4}
& \textbf{FARoS W/T/L}
& $\boldsymbol{\overline{\Delta N}_{\mathrm{SWAP}}}$
& $\boldsymbol{\overline{\Delta N}_{2Q}}$
& $\boldsymbol{\overline{\Delta D}}$
& \textbf{Interventions}
& \textbf{Safe W/T/L} \\
\midrule

\texttt{hs4\_n4}
& 4 & 4 & 2 & W1/T2/L1
& $0.00$ & $0.00$ & $+0.50$ & 4
& W1/T3/L0 \\

\texttt{qec\_en\_n5}
& 5 & 10 & 0 & W0/T4/L0
& -- & -- & -- & 0
& W0/T4/L0 \\

\texttt{qaoa\_n6}
& 6 & 54 & 4 & W4/T0/L0
& $-2.25$ & $-6.75$ & $-11.50$ & 33
& W4/T0/L0 \\

\texttt{sat\_n7}
& 7 & 60 & 0 & W0/T4/L0
& -- & -- & -- & 0
& W0/T4/L0 \\

\texttt{dnn\_n8}
& 8 & 192 & 4 & W4/T0/L0
& $-0.25$ & $-0.75$ & $-50.25$ & 72
& W4/T0/L0 \\

\texttt{adder\_n10}
& 10 & 65 & 0 & W0/T4/L0
& -- & -- & -- & 0
& W0/T4/L0 \\

\texttt{ising\_n10}
& 10 & 90 & 4 & W2/T0/L2
& $+1.00$ & $+3.00$ & $-17.00$ & 135
& W2/T2/L0 \\

\texttt{qf21\_n15}
& 15 & 115 & 3 & W3/T1/L0
& $-2.00$ & $-6.00$ & $-3.00$ & 3
& W3/T1/L0 \\

\texttt{dnn\_n16}
& 16 & 384 & 4 & W1/T0/L3
& $+4.75$ & $+14.25$ & $-42.00$ & 855
& W1/T3/L0 \\

\texttt{qec9xz\_n17}
& 17 & 32 & 4 & W4/T0/L0
& $-10.00$ & $-30.00$ & $-37.00$ & 57
& W4/T0/L0 \\

\texttt{bv\_n19}
& 19 & 18 & 0 & W0/T4/L0
& -- & -- & -- & 0
& W0/T4/L0 \\

\texttt{qram\_n20}
& 20 & 136 & 3 & W3/T1/L0
& $0.00$ & $0.00$ & $-2.33$ & 4
& W3/T1/L0 \\

\texttt{cat\_state\_n22}
& 22 & 21 & 0 & W0/T4/L0
& -- & -- & -- & 0
& W0/T4/L0 \\

\texttt{ising\_n26}
& 26 & 50 & 4 & W3/T0/L1
& $-1.00$ & $-3.00$ & $+19.50$ & 118
& W3/T1/L0 \\

\texttt{wstate\_n27}
& 27 & 52 & 4 & W3/T0/L1
& $-12.75$ & $-38.25$ & $-21.50$ & 75
& W3/T1/L0 \\

\bottomrule
\end{tabular}
\end{table}



\clearpage
\section{Block-Capacity Analysis}
\label{app:block_capacity}

\begin{multicols}{2}
Table~\ref{tab:supp_block_capacity} presents the detailed results for the four block capacities considered in Section~\ref{subsec:block_capacity_results}. Each comparison is performed over the original 120 cases using the same block capacity for FARoS and the staged baseline. The routing metrics are aggregated over all cases.
\end{multicols}

\begin{table}[H]
\centering
\caption{Compilation results for different block capacities. Runtime is the mean of case-level medians from the block-capacity experiment.}
\label{tab:supp_block_capacity}
\small
\setlength{\tabcolsep}{5pt}
\begin{tabular}{crrrrrrr}
\toprule
$\boldsymbol{b}$ & \textbf{Baseline 2Q} & \textbf{FARoS 2Q} & \textbf{2Q Redn. (\%)} & \textbf{Depth Redn. (\%)} & \textbf{W/T/L} & \textbf{Baseline (s)} & \textbf{FARoS (s)} \\
\midrule
1 & 35,429 & 30,983 & 12.55 & 7.18    & 71/30/19 & 0.4218 & 0.5424 \\
2 & 32,345 & 28,577 & 11.65 & 2.80    & 77/24/19 & 0.2280 & 0.5436 \\
4 & 28,448 & 26,819 & 5.73  & $-0.96$ & 58/21/41 & 0.1292 & 0.4494 \\
8 & 26,348 & 26,240 & 0.41  & $-2.20$ & 48/25/47 & 0.0781 & 0.4047 \\
\bottomrule
\end{tabular}
\end{table}


\section{Scheduling Weight Analysis}
\label{app:weight_sensitivity}

\begin{multicols}{2}
Table~\ref{tab:supp_weights} presents the complete results of the weight-sensitivity experiments described in Section~\ref{subsec:weight_results}. For each experiment, one weight is varied while the remaining weights retain their reference values, except for the distance-only configuration. The staged baseline produces 32,345 routed 2Q gates over the 120 cases.
\end{multicols}

\begin{table}[H]
\centering
\caption{Sensitivity of FARoS to the scheduling weights. All reductions are relative to the matched staged baseline.}
\label{tab:supp_weights}
\small
\setlength{\tabcolsep}{6pt}
\begin{tabular}{lccccrrrr}
\toprule
\textbf{Configuration} & $w_d$ & $w_f$ & $w_e$ & $w_\tau$ & \textbf{Routed 2Q} & \textbf{2Q Redn. (\%)} & \textbf{Depth Redn. (\%)} & \textbf{W/T/L} \\
\midrule
Reference       & 1.0 & 0.5  & 0.25  & 0.25  & 28,577 & 11.65 & 2.80 & 77/24/19 \\
\midrule
Distance half   & 0.5 & 0.5  & 0.25  & 0.25  & 28,874 & 10.73 & 2.54 & 77/24/19 \\
Distance double & 2.0 & 0.5  & 0.25  & 0.25  & 28,517 & 11.83 & 2.86 & 76/24/20 \\
Distance zero   & 0   & 0.5  & 0.25  & 0.25  & 29,846 & 7.73  & 1.63 & 66/24/30 \\
\midrule
Lookahead half   & 1.0 & 0.25 & 0.25  & 0.25  & 28,661 & 11.39 & 2.51 & 77/24/19 \\
Lookahead double & 1.0 & 1.0  & 0.25  & 0.25  & 28,607 & 11.56 & 3.06 & 79/24/17 \\
Lookahead zero   & 1.0 & 0    & 0.25  & 0.25  & 28,682 & 11.32 & 2.49 & 78/24/18 \\
\midrule
Error half   & 1.0 & 0.5 & 0.125 & 0.25 & 28,427 & 12.11 & 2.98 & 79/22/19 \\
Error double & 1.0 & 0.5 & 0.5   & 0.25 & 28,772 & 11.05 & 2.83 & 78/24/18 \\
Error zero   & 1.0 & 0.5 & 0     & 0.25 & 28,415 & 12.15 & 2.91 & 78/22/20 \\
\midrule
Duration half   & 1.0 & 0.5 & 0.25 & 0.125 & 28,550 & 11.73 & 2.95 & 78/24/18 \\
Duration double & 1.0 & 0.5 & 0.25 & 0.5   & 28,652 & 11.42 & 2.77 & 79/22/19 \\
Duration zero   & 1.0 & 0.5 & 0.25 & 0     & 28,493 & 11.91 & 3.08 & 78/24/18 \\
\midrule
Distance only & 1.0 & 0 & 0 & 0 & 28,439 & 12.08 & 2.90 & 78/24/18 \\
\bottomrule
\end{tabular}
\end{table}

\end{document}